\documentclass[conference]{IEEEtran}
\IEEEoverridecommandlockouts
\usepackage{cite}
\usepackage{amsmath,amssymb,amsfonts}
\usepackage{algorithmic}
\usepackage{graphicx}
\usepackage{balance}
\usepackage{textcomp}
\usepackage{hyperref}
\usepackage{xcolor}
\usepackage{multirow}
\usepackage{eso-pic}
\def\BibTeX{{\rm B\kern-.05em{\sc i\kern-.025em b}\kern-.08em
    T\kern-.1667em\lower.7ex\hbox{E}\kern-.125emX}}

\begin{document}

\AddToShipoutPictureBG*{%
  \AtPageUpperLeft{%
    \raisebox{-0.45in}{%
      \makebox[\paperwidth][c]{%
        \normalfont\small Accepted in the 7th IEEE Cyber Awareness and Research Symposium, 2026%
      }%
    }%
  }%
}

\title{
PDFxRay: A RAG-Enhanced LLM Framework for Explainable Malicious PDF Detection in Healthcare
\vspace{-15pt}
}

\author{
\IEEEauthorblockN{\textsuperscript{} Sharif Noor Zisad}
\IEEEauthorblockA{\textit{Department of Computer Science} \\
\textit{University of Alabama at Birmingham}\\
Birmingham, Alabama, USA \\
szisad@uab.edu\vspace{-32pt}}
\and
\IEEEauthorblockN{\textsuperscript{}Ragib Hasan}
\IEEEauthorblockA{\textit{Department of Computer Science} \\
\textit{University of Alabama at Birmingham}\\
Birmingham, Alabama, USA \\
ragib@uab.edu\vspace{-32pt}}
}

\maketitle

\maketitle

\begin{abstract}
\label{sec:abstract}
As healthcare organizations continue to use digital documents, PDF files have become a common format for sharing medical reports, patient records, forms, referrals, and other healthcare documents. However, some PDF files may contain hidden malicious content even though they appear normal. In healthcare settings, where staff frequently open PDF attachments, these files can be used to spread malware, steal sensitive information, install ransomware, or gain unauthorized access to hospital systems and patient data.
To address this problem, we present PDFxRay, a Retrieval-Augmented Generation (RAG) enhanced Large Language Model framework for explainable malicious PDF detection in healthcare security. PDFxRay combines PDF feature extraction, a knowledge base of malicious PDF indicators, retrieval augmented generation, and LLM based reasoning. The system analyzes the structure of a PDF file, retrieves relevant malicious and benign patterns from the knowledge base, and produces an explainable decision that includes supporting evidence, a risk level, a confidence score, and recommended actions.
We evaluated PDFxRay in a binary classification setting and compared it with static rule based approaches. The static methods achieved accuracies of 70.19\% and 58.51\% on two threshold while the RAG enhanced fallback model and the full RAG+LLM model achieved 90.06\% accuracy and 100\% precision. These results show that incorporating RAG based contextual knowledge improves the detection of malicious PDF files while maintaining zero false positives on the evaluated dataset. Overall, PDFxRay provides a lightweight and explainable solution for improving PDF document security in healthcare environments.
\end{abstract}


\vspace{-10pt} 
\section{Introduction} 
\label{sec:introduction} 
\vspace{-5pt} 
Healthcare organizations increasingly depend on digital documents for daily communication and clinical operations. Medical reports, referral letters, discharge summaries, insurance forms, laboratory results, hiring documents, and administrative notices are commonly exchanged as Portable Document Format (PDF) files. This makes the PDF one of the most frequently used document formats in medical environments. However, the same convenience also creates a security risk. A PDF file may look like a normal medical report or resume, but it can hide malicious structures such as JavaScript, OpenAction triggers, embedded files, launch actions, external links, encrypted objects, and obfuscated streams~\cite{cicpdfmal2022,sans2022pdf}. When such a file is opened by a healthcare worker, it may become an entry point for malware, credential theft, ransomware, or unauthorized access to sensitive patient information. 

This problem is especially important in healthcare security because hospitals and clinics are frequent targets of cyberattacks. Recent reports show that ransomware continues to affect healthcare organizations and can disrupt clinical operations, delay patient care, and expose protected health information~\cite{hhs2024ransomware,sophos2024healthcare}. Healthcare data breaches can also create large financial and operational consequences. For instance, the 2024 Change Healthcare ransomware incident affected the protected health information of millions of individuals and disrupted healthcare services across the United States~\cite{jiang2025ransomware}. One common attack path begins with social engineering, where attackers send email to a hospital human resources employee pretending to be a nurse, physician, or technician applying for a job. The email contains a PDF file named like a resume or curriculum vitae. When opened, the PDF appears to show a normal resume, but internally it contains suspicious objects such as JavaScript and OpenAction entries. In another case, a PDF may contain a link that redirects the employee to a credential-harvesting site~\cite{butler2016reaper} or downloads a second-stage payload~\cite{radhakrishnan2019survey}. 
Healthcare ransomware groups have also been observed using phishing and spearphishing as initial access methods~\cite{hhs2024qilin}. 

Existing PDF security tools often focus on signatures, static rules, sandboxing, or machine learning models. These approaches can be useful, but they often provide limited explanation. A tool may label a file as malicious without showing which PDF structures caused the decision. This can make it difficult for healthcare staff, IT teams, and security analysts to understand the risk and decide what action to take. In healthcare, explainability is important since security decisions may affect clinical workflows, document access, and organizational trust. 

To address this challenge, we propose PDFxRay, a RAG-enhanced Large Language Model (LLM) framework for explainable malicious PDF detection in healthcare. PDFxRay does not train a new AI model. Instead, it uses static PDF feature extraction, a retrieval-augmented knowledge base, and LLM-based reasoning. The system scans an uploaded PDF for structural indicators and make a PDF security profile. The profile is then matched with relevant benign and malicious PDF patterns derived from the CIC-Evasive-PDFMal2022 dataset and PDF malware analysis knowledge~\cite{cicpdfmal2022,sans2022pdf}. Finally, the LLM agent generate an explainable decision. 

\noindent\textbf{Contribution:} The main contributions of this paper include: 
\vspace{-5pt}
\begin{enumerate} 
    \item We developed PDFxRay, a RAG-enhanced LLM framework for explainable malicious PDF detection in healthcare environments. 
    \item We created a RAG knowledge base using PDF malware indicators and CIC-Evasive-PDFMal2022 based patterns to support grounded LLM reasoning. 
    \item We evaluated PDFxRay against static-rule baselines and showed that the RAG-enhanced approaches improve detection performance with human-readable explanations. 
\end{enumerate} 
\vspace{-5pt}
\noindent\textbf{Organization:} The remainder of this paper is organized as follows: Section \ref{sec:background} provides background on malicious PDF files, healthcare security, and retrieval-augmented LLMs. Section \ref{sec:literature} reviews related work on PDF malware detection, healthcare cybersecurity, and LLM-based malware analysis. Section \ref{sec:methodology} describes the design and workflow of PDFxRay. Section \ref{sec:results} presents the experimental setup and results. Finally, Section \ref{sec:conclusion} concludes the paper and discusses future research directions.
\vspace{-10pt}
\vspace{-10pt}
\section{Background}
\label{sec:background}
\vspace{-5pt}

\subsection{PDF Documents in Healthcare Security}
\vspace{-5pt}
PDF documents are widely used in healthcare communication because they preserve formatting, are easy to share, and can be opened across different systems. Hospitals and clinics commonly use PDF files for medical reports, discharge summaries, referral letters, lab results, billing forms, insurance documents, and administrative records. In many cases, PDF files are also used as email attachments between healthcare staff, patients, vendors, and external organizations. This makes PDF documents an important part of daily  workflows.

However, the same trust in PDF files can create security risks. A PDF may look like a normal document when opened, but internally it can contain hidden structures that may be abused by attackers. These structures include JavaScript, OpenAction triggers, embedded files, launch actions, external links, form submissions, encrypted objects, and obfuscated streams~\cite{cicpdfmal2022,sans2022pdf}. If a healthcare employee opens such a document, the file may act as the first step in an attack. This is especially concerning in medical environments sicne compromised systems may expose protected health information, interrupt patient care, or support ransomware activity~\cite{hhs2024ransomware,sophos2024healthcare}.
\vspace{-15pt}
\subsection{Malicious PDF Files}
\vspace{-5pt}
A malicious PDF is a PDF document that contains hidden content or behavior designed to harm a system, steal information, or support an attack. Unlike an executable file, a malicious PDF may appear harmless because it can display normal text, images, or forms. For instance, a PDF may appear to be a resume, invoice, medical report, or lab result, while internally containing suspicious objects. This makes PDF-based attacks difficult for users to notice.

PDF files have a complex internal structure. They may contain objects, streams, actions, annotations, forms, embedded files, and metadata. Some of these features are legitimate while the attackers may misuse them. For instance, \texttt{/OpenAction} can define behavior that happens when the PDF is opened, \texttt{/JavaScript} can contain script logic, \texttt{/URI} can point users to external websites, and \texttt{/EmbeddedFile} can store attached content inside the PDF~\cite{sans2022pdf}. The CIC-Evasive-PDFMal2022 dataset identifies many static PDF features that are useful for malicious PDF detection~\cite{cicpdfmal2022}.





\vspace{-5pt}
\subsection{Retrieval-Augmented Generation}
\vspace{-5pt}

Retrieval-Augmented Generation (RAG) is an approach that improves language model responses by retrieving relevant external knowledge before generating an answer~\cite{lewis2020rag}. Instead of relying only on what the model already knows, a RAG system first searches a knowledge base and then provides the retrieved information to the model. This helps the model generate responses that are more grounded and more relevant to the specific input.

In PDFxRay, RAG is used to connect the extracted PDF features with known malicious and benign PDF patterns. The knowledge base includes PDF malware indicators, dataset-derived patterns, risk descriptions, and MITRE ATT\&CK mappings~\cite{zisad2024towards}. When a PDF is uploaded, PDFxRay converts the extracted features into a query and retrieves the most relevant knowledge records. This retrieved context is then passed to the LLM. As a result, the LLM can explain the file using specific evidence rather than giving a generic answer.

\vspace{-5pt}
\subsection{LLM-Based Malware Explanation}
\vspace{-5pt}

Large Language Models (LLMs) are increasingly being explored for cybersecurity tasks such as malware analysis, threat explanation, and incident triage. Recent work such as MalGTA shows that LLMs can support malware tactical analysis when combined with sandbox reports, threat intelligence, and RAG-based retrieval~\cite{guo2025malgta}. This is important because malware detection is not only about deciding whether a file is harmful. Security analysts also need to understand why the file is malicious and what action should be taken.

PDFxRay uses the LLM as an explanation and reasoning layer. The LLM does not directly inspect the raw PDF or make an unsupported guess. Instead, it receives the extracted PDF security profile and the retrieved RAG context. The LLM then generates a verdict such as benign, suspicious, malicious, or inconclusive. It also provides the key evidence, confidence level, risk level, matched patterns, MITRE mapping, and recommended action. This makes the system more useful for healthcare as it explains the reason behind the decision.

\vspace{-5pt}
\subsection{Explainability in Healthcare Security}
\vspace{-5pt}

Explainability is especially important in healthcare security. If a security tool blocks a document without explanation, healthcare staff may not understand whether the file is truly malicious or whether it is a false alarm. This can create workflow delays and reduce trust in the system. On the other hand, if a tool clearly explains that a PDF contains \texttt{/OpenAction}, JavaScript, or a suspicious embedded file, the user and security team can better understand the risk.

PDFxRay is designed to provide this type of explanation. It does not only classify a PDF as safe or unsafe. It shows the evidence found in the file, connects that evidence to known PDF malware patterns, and provides a readable explanation. This makes the system useful not only as a detector, but also as a security awareness and decision-support tool for healthcare.
\begin{figure*}[!ht]
    \includegraphics[width=1.9\columnwidth]{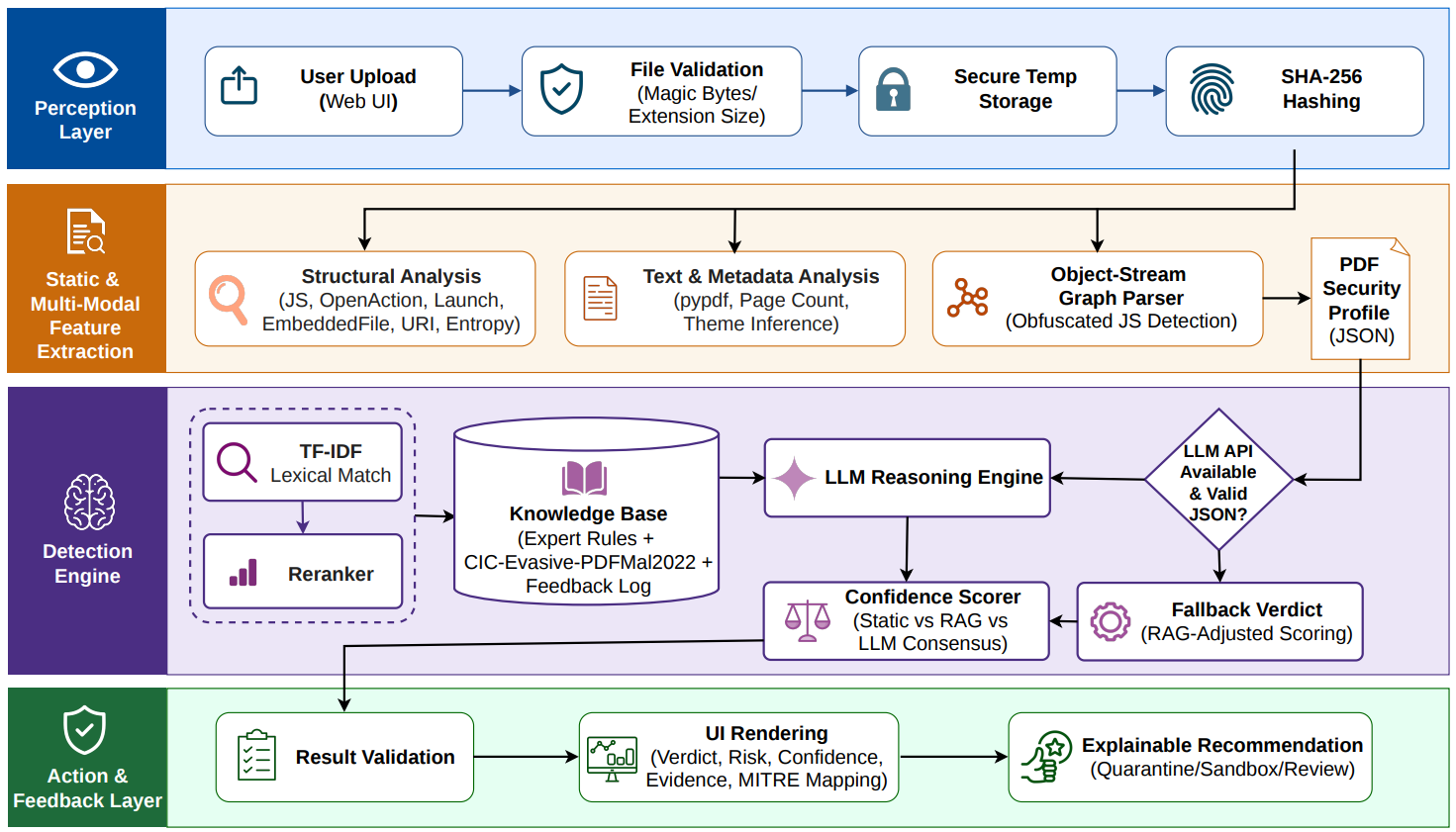}
    \vspace{-8pt}
    \centering
    \caption{The System Architecture of PDFxRay, detailing the flow from PDF ingestion to explainable verdict generation.}
    \label{fig_system_architecture}
    \vspace{-20pt}
\end{figure*}

\vspace{-20pt}
\section{Literature Review} 
\label{sec:literature} 
\vspace{-5pt} 
The detection of malicious PDF files has been studied for many years using signature-based, rule-based, static analysis, dynamic analysis, and machine learning methods. However, the increasing complexity of PDF documents and the rise of socially engineered attacks have made this problem more challenging. Traditional PDF malware detection systems often rely on static analysis. Static analysis checks the internal structure of a PDF without opening or executing the file. The SANS Internet Storm Center explains that malicious PDF objects such as JavaScript, OpenAction entries, and links should be carefully inspected because they may trigger behavior when a document is opened~\cite{sans2022pdf}. 
However, static analysis alone often gives only feature-level output and does not explain the broader security meaning. 

Several machine learning approaches have been proposed to improve malicious PDF detection. Some studies have used supervised learning models such as decision trees, support vector machines, random forests, and ensemble models to classify files as benign or malicious~\cite{malik2022static,kamdan2025static}. These methods can achieve strong detection performance when trained and tested on labeled datasets. However, they often require model training, feature engineering, and careful dataset selection. 

Recent work has also explored explainable and interpretable malware detection. 
Some studies have attempted to combine machine learning with feature importance analysis or decision rules to make PDF malware detection more transparent~\cite{chandana2025pdf}. These approaches improve trust compared with black-box classification~\cite{holm2019defense}. However, they are usually focused on the model's internal decision logic rather than generating natural-language explanations for users~\cite{saqib2024comprehensive}. In healthcare environments, a useful tool should not only detect that a file is malicious, it should also explain which PDF structures are suspicious and what action the user should take. 

Dynamic analysis executes a file in an isolated environment to observe runtime behavior such as process creation, file modification, registry changes, and network connections~\cite{or2019dynamic}. This approach can identify behaviors that static analysis may miss. However, dynamic analysis can be slow, resource-intensive, and vulnerable to evasion techniques. Malware may delay execution, detect virtual machines, or require user interaction before showing malicious behavior~\cite{aouayej2025review}. For healthcare document workflows, where users may need quick feedback before opening a PDF, a lightweight approach can be more practical. 

The rise of Large Language Models (LLMs) has created new opportunities for cybersecurity analysis. LLMs can summarize complex security evidence, explain attack behavior, and assist analysts in interpreting threat indicators. Recent studies show that LLMs are increasingly being explored for threat intelligence, malware analysis, phishing detection, vulnerability analysis, and security operations~\cite{alqahtani2026llmcyber}. However, using an LLM alone for malware detection can be risky since the model may hallucinate or make unsupported claims. 

Retrieval-Augmented Generation (RAG) helps address this limitation by retrieving relevant knowledge before the LLM generates a response. MalGTA uses an LLM with RAG and sandbox-based dynamic profiling to support ATT\&CK-aligned malware tactical analysis~\cite{guo2025malgta}. This work shows that RAG can help reduce hallucination and improve context-aware malware reasoning. However, MalGTA focuses mainly on general malware tactical analysis using sandbox reports. It does not focus on lightweight PDF detection for healthcare document workflows. Recent work has shown that RAG systems can be vulnerable to poisoning or adversarial manipulation of the knowledge base~\cite{ikbarieh2025ragattack}. Therefore, the quality and trustworthiness of the retrieved knowledge are very important. 

From the existing literature, we observe that many PDF malware detection systems focus mainly on classification accuracy and do not provide user-friendly explanations. Machine learning-based methods require training and may not be easy to adapt without retraining. Sandbox-based methods can be powerful, although it is too heavy for lightweight document screening~\cite{jamalpur2018dynamic}. LLM-based malware analysis is promising, but it must be grounded in reliable evidence to avoid hallucination. Very few systems focus specifically on explainable malicious PDF detection in healthcare environments. 


\vspace{-5pt}
\section{Methodology}
\label{sec:methodology}
The system architecture of PDFxRay as shown in Figure \ref{fig_system_architecture}, consists of four main layers which are described as follows.

\subsection{Perception Layer}

The Perception Layer is the entry point of PDFxRay and is responsible for receiving uploaded PDF files, validating them, and preparing them for analysis. Users upload PDF documents through a web based interface, where the files may represent medical reports, patient records, referral letters, insurance forms, billing documents, or other healthcare related files. To ensure security, PDFxRay validates each uploaded file by checking its extension, verifying the PDF magic bytes, and confirming that the file size is within acceptable limits. Unlike approaches that rely only on file names, PDFxRay verifies the actual file structure to detect files disguised with misleading names or fake extensions. Once the file passes validation, it is stored temporarily in a secure location for static analysis without being executed. During this process, the system computes a SHA-256 hash to generate a unique fingerprint for logging, duplicate detection, result tracking, and future comparison. After the analysis is complete, the temporary file is automatically removed to minimize the risk of retaining potentially malicious files on the server.

\vspace{-5pt}
\subsection{Static and Multi-Modal Feature Extraction}

After the file is validated and hashed, PDFxRay performs static feature extraction without executing the PDF. The system analyzes the document structure, text, metadata, object relationships, and potential obfuscation techniques to build a comprehensive PDF Security Profile. During structural analysis, PDFxRay searches for suspicious PDF elements commonly associated with malicious behavior. These are:

\begin{itemize}
    \item \texttt{/JS} and \texttt{/JavaScript}: indicate JavaScript content.
    \item \texttt{/OpenAction}: indicates an action that may run when the PDF is opened.
    \item \texttt{/AA}: indicates additional actions associated with document events.
    \item \texttt{/Launch}: indicates external program launch behavior.
    \item \texttt{/EmbeddedFile}: indicates embedded files inside PDF.
    \item \texttt{/URI}: indicates external links.
    \item \texttt{/SubmitForm}: indicates form submission behavior.
    \item \texttt{/AcroForm} and \texttt{/XFA}: indicate form structures.
    \item \texttt{/ObjStm} and \texttt{/Encrypt}: indicate object streams or encrypted content that may hide suspicious objects.
\end{itemize}

These indicators are not always malicious by themselves. For instance, a PDF may contain a legitimate external link. However, when multiple high-risk features appear together, such as \texttt{/JavaScript}, \texttt{/OpenAction}, and \texttt{/URI}, the file becomes more suspicious.

The system also extracts document metadata, page count, and a sample of visible text to identify the apparent purpose of the PDF, such as a medical report, referral letter, invoice, or resume. This contextual information is useful because attackers often manipulate malicious PDFs as legitimate healthcare documents. In addition, PDFxRay examines object stream relationships to detect hidden or obfuscated content, including compressed objects, nested structures, or encoded JavaScript that may evade traditional detection methods. Finally, the system computes entropy based indicators to estimate the presence of compressed, encrypted, or obfuscated data. Although high entropy alone does not confirm malicious behavior, it provides valuable evidence that is incorporated into the final PDF Security Profile for subsequent reasoning and decision.

\vspace{-8pt}
\subsection{PDF Security Profile Generation}
\vspace{-5pt}
After feature extraction, PDFxRay generates a structured PDF Security Profile in JSON format that summarizes the extracted evidence. Instead of sending the entire PDF to the LLM, PDFxRay uses this profile as an intermediate representation, reducing input size, improving safety, and enabling more focused reasoning.



A simplified PDF Security Profile is shown below:
\vspace{-10pt}
\begin{verbatim}
{
  "file_type": "PDF",
  "visible_theme": "resume_or_cv",
  "sha256": "file_hash",
  "static_score": 75,
  "found_features": [
    "Javascript",
    "OpenAction"
  ],
  "evidence": [
    "PDF contains JS-related objects.",
    "PDF contains /OpenAction.",
    "PDF contains URI indicators."
  ]
}
\end{verbatim}



\vspace{-13pt}
\subsection{Detection Engine}
The Detection Engine is the core decision-making component of PDFxRay. It uses the PDF Security Profile, the RAG knowledge base, lexical matching, reranking, LLM reasoning, fallback scoring, and confidence estimation to produce a final decision. This layer is designed to support both LLM-based explanation and deterministic fallback decisions.

\subsubsection{Knowledge Base}

The Knowledge Base contains three main types of information. First, it includes expert-defined PDF security rules that describe why indicators such as \texttt{/OpenAction}, \texttt{/JavaScript}, \texttt{/Launch}, and \texttt{/EmbeddedFile} may be risky. Second, it includes dataset-derived patterns from CIC-Evasive-PDFMal2022. These records describe malicious and benign PDF feature patterns. Third, it includes a feedback log, which can store corrected decisions or analyst feedback for future improvement.


\subsubsection{TF-IDF Lexical Matching}

PDFxRay uses a TF-IDF lexical matching module to compare the PDF Security Profile with records in the Knowledge Base. The security profile is converted into a text query containing detected features, static score, evidence, URLs, and visible theme. The TF-IDF module then retrieves knowledge records that share similar terms and concepts with the query.

\subsubsection{Reranker}

After the initial TF-IDF retrieval, a reranker is used to refine the retrieved results. The reranker prioritizes records that are more relevant to the specific PDF profile. 
This step improves the quality of the context provided to the LLM.



\subsubsection{LLM Reasoning Engine}

When the LLM API is available, the LLM Reasoning Engine receives the PDF Security Profile and the retrieved RAG context. The LLM analyzes the detected indicators, compares them with relevant knowledge-base patterns, and generates an evidence-based explanation. It reasons only over the extracted evidence and retrieved context. This helps to reduce unsupported predictions and makes the output more grounded.

\subsubsection{Fallback Verdict with RAG-Adjusted Scoring}

PDFxRay includes a fallback module for cases where the LLM API is unavailable or the LLM response is invalid. This module uses RAG-adjusted scoring. It starts with the static risk score and modifies it based on the similarity of retrieved knowledge records. If the file matches high-risk RAG patterns, the score is increased. If the file matches benign patterns and the static score is low, the score is reduced.

\subsubsection{Confidence Scorer}

The Confidence Scorer combines signals from three sources, including static analysis, RAG retrieval, and LLM reasoning. If all three sources agree, the confidence score is higher. If the static features suggest risk but the retrieved context is weak, the confidence is lower. Similarly, if the LLM decision conflicts with fallback decision, the result can be treated with caution. This consensus based score helps to understand how reliable is the final decision.

\vspace{-8pt}
\section{Experiment and Results}
\label{sec:results}
\vspace{-5pt}

The experiment was performed using a PDF test dataset designed to evaluate the ability of PDFxRay to distinguish between benign and malicious PDF documents. We evaluated four models, including Static Rules Only with threshold 30, Static Rules Only with threshold 55, Static + RAG Fallback, and Static + RAG + LLM Explanation. The static-only methods classify files based only on the extracted static feature score. The RAG fallback model adjusts the decision using retrieved knowledge from the PDF malware knowledge base. The full PDFxRay model uses static PDF features, RAG-based retrieval, and LLM-based explanation to produce an interpretable result. The complete experimental results are shown in Table \ref{tab:full_results}.

\vspace{-22pt}
\begin{table}[!ht]
    \small
    \centering
    \caption{Experimental Results}
    \label{tab:full_results}
    \vspace{-8pt}
    \renewcommand{\arraystretch}{1.15}
    \resizebox{\columnwidth}{!}{%
    \begin{tabular}{|p{2.5cm}|c|c|c|c|}
    \hline
     \textbf{Method} & \textbf{Accuracy} & \textbf{Precision} & \textbf{Recall} & \textbf{F1-Score} \tabularnewline
    \hline
      Static only, Threshold 30 & 0.7019 & 1.0000 & 0.3003 & 0.4619 \\
    \hline
      Static only, Threshold 55 & 0.5851 & 1.0000 & 0.0262 & 0.0511 \\
    \hline
      Static + RAG Fallback & 0.9006 & 1.0000 & 0.7668 & 0.8680 \\
    \hline
      Static + RAG + LLM Explanation & 0.9006 & 1.0000 & 0.7668 & 0.8680 \\
    \hline
    \end{tabular}
    }
    \vspace{-12pt}
\end{table}

As shown in Table \ref{tab:full_results}, the static-rule method with threshold 30 achieved an accuracy of 70.19\%, precision of 1.00, recall of 0.3003, and F1-score of 0.4619. The stricter static-rule method with threshold 55 achieved only 58.51\% accuracy and a very low recall of 0.0262. Although both static-only methods achieved perfect precision and zero false positives, their recall values were weak. This means that they were conservative and failed to identify many malicious PDFs.

\begin{figure}[!ht]
    \centering
    \includegraphics[width=1\columnwidth]{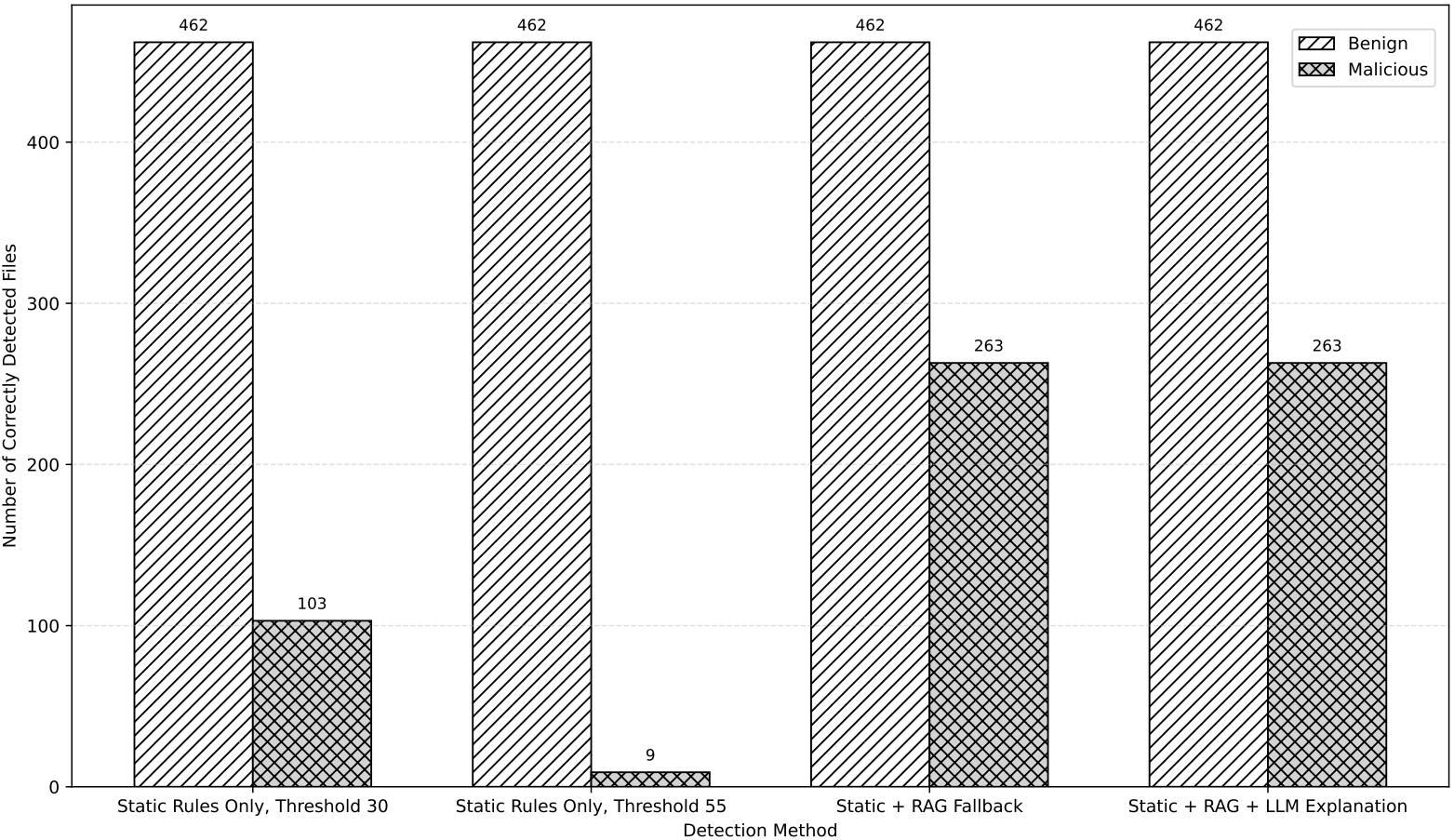}
    \vspace{-20pt}
    \caption{Number of correctly identified files in each model.}
    \label{fig:correct_detection_bar}
    \vspace{-10pt}
\end{figure}

The Static + RAG Fallback model achieved significantly better results, with 90.06\% accuracy, 1.00 precision, 0.7668 recall, and 0.8680 F1-score. This demonstrates that RAG-based contextual retrieval improves malicious PDF detection by comparing extracted PDF features with relevant malicious and benign PDF patterns. The Static + RAG + LLM Explanation model achieved the same quantitative performance as the RAG fallback model. However, it provides readable explanations, matched patterns, risk level, confidence, and recommended action. Therefore, even when the detection metrics are the same, the LLM-based model is more useful for healthcare security because it helps users understand why a PDF is malicious. Figure \ref{fig:correct_detection_bar} shows the number of correctly identified files in each class for every method.

\vspace{-10pt}

According to Figure \ref{fig:correct_detection_bar}, all four methods correctly identified 462 benign PDF files. This confirms that none of the methods generated false positives in this evaluation. However, the models showed major differences in detecting malicious files. The Static Rules Only model with threshold 30 correctly identified 103 malicious PDFs, while the threshold 55 model identified only 9. In contrast, both RAG-enhanced methods correctly identified 263 malicious PDFs. This shows that RAG-based retrieval adds useful context beyond simple static scores and helps the system detect more malicious files without increasing false positives. 
Table~\ref{tab:literature_comparison} compares the key capabilities of existing approaches with PDFxRay, demonstrating that our system provides a more comprehensive set of features.
\begin{table}[!ht]
    \vspace{5pt}
    \centering
    \footnotesize
    \footnotesize
    \caption{Comparison between the existing frameworks and our system}
    \label{tab:literature_comparison}
    \vspace{-8pt}
    \renewcommand{\arraystretch}{1.2}
    \resizebox{\columnwidth}{!}{%
    \begin{tabular}{|p{2cm}|c|c|c|c|c|c|c|}
    \hline
    \textbf{Reference} &
    \multicolumn{7}{c|}{\textbf{Properties}}\\
    \cline{2-8}
    &
    \rotatebox{90}{\textbf{PDF-Specific}} &
    \rotatebox{90}{\textbf{Healthcare Focus}} &
    \rotatebox{90}{\textbf{Static Feature Analysis}} &
    \rotatebox{90}{\textbf{Uses RAG}} &
    \rotatebox{90}{\textbf{Uses LLM}} &
    \rotatebox{90}{\textbf{Explainable Output}} &
    \rotatebox{90}{\textbf{No Model Training}} \\
    \hline
    ~\cite{cicpdfmal2022} & \checkmark & & \checkmark & & & & \\
    \hline
    ~\cite{sans2022pdf} & \checkmark & & \checkmark & & \checkmark & \checkmark & \\
    \hline
    ~\cite{malik2022static,kamdan2025static} & \checkmark & & \checkmark & & & & \\
    \hline
    ~\cite{chandana2025pdf} & \checkmark & & \checkmark & & \checkmark & & \\
    \hline
    ~\cite{guo2025malgta} & & & \checkmark & \checkmark & \checkmark & & \\
    \hline
    ~\cite{alqahtani2026llmcyber} & & & \checkmark & \checkmark & \checkmark & & \\
    \hline
    Our System & \checkmark & \checkmark & \checkmark & \checkmark & \checkmark & \checkmark & \checkmark \\
    \hline
    \end{tabular}
    }
\vspace{-16pt}
\end{table}

\begin{figure}[!ht]
    \centering
    \includegraphics[width=0.95\columnwidth]{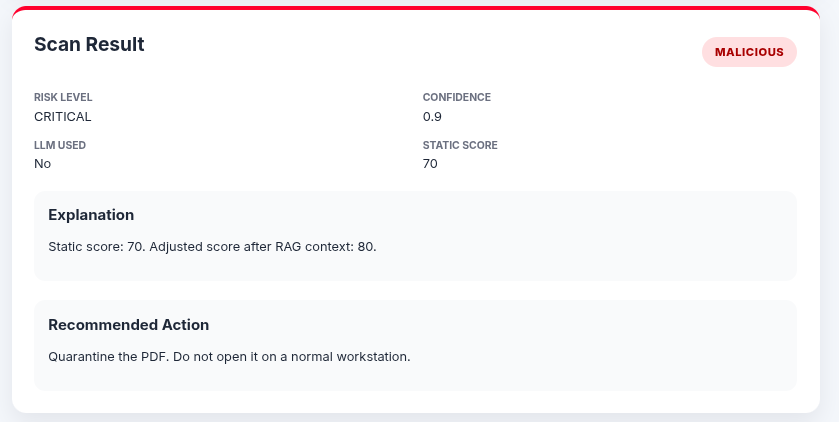}
    \vspace{-12pt}
    \caption{Scan result interface showing risk level, confidence, and explanation.}
    \label{fig:ui_scan_result}
    \vspace{-8pt}
\end{figure}

Figure \ref{fig:ui_scan_result} shows the scan result interface of PDFxRay which shows the decision, explanation and the recommendation. 

\vspace{-12pt}

\vspace{-2pt}
\section{Conclusion}
\label{sec:conclusion}
\vspace{-2pt}

In this paper, we presented PDFxRay, a RAG-enhanced LLM framework for explainable malicious PDF detection in healthcare environments. Our work demonstrates that combining static PDF feature extraction with retrieval-augmented reasoning can improve the detection of malicious PDF documents while also providing explanations that are understandable to users. Instead of training a new AI model, PDFxRay extracts important PDF indicators and form-related structures, then compares them against a PDF security knowledge base. The retrieved context is used by the LLM to generate an evidence-based verdict, risk level, confidence score, matched patterns, MITRE ATT\&CK mapping, and recommended action.

The experimental results demonstrate that static rule based approaches alone are not sufficient for reliable malicious PDF detection. While the static baselines produced lower detection performance, integrating retrieval augmented generation (RAG) substantially improved classification performance by reducing false negatives while maintaining zero false positives on the evaluated dataset. Although the addition of the Large Language Model (LLM) did not further improve the classification metrics, it provided clear and explainable reasoning for each decision. This explainability is especially valuable in healthcare environments, where users must understand why a PDF is considered malicious before deciding whether to open it, quarantine it, or forward it for further investigation.



While the current prototype demonstrates the effectiveness of a RAG-enhanced LLM approach, several future directions still there. In future, we would evaluate on larger real-world PDF malware datasets and real benign healthcare documents. The system can be extended with dynamic sandbox analysis to observe runtime behavior when static indicators are insufficient. PDFxRay can be integrated with email gateways, hospital document systems, and DLP tools to scan PDFs automatically, advancing it from a research prototype to a practical healthcare security layer.


\balance
\bibliographystyle{IEEEtran}
\bibliography{references}
\end{document}